# Large Field of View Imaging with a Mid-Wave Infrared Metalens Array

**Jessie Wei,[1] Zhihao Zhou,[2] Rose Johnson,[2] Myunghoo Lee,[2] Zachary Coppens,[3] Arka Majumdar,[1,2] and Johannes E. Fröch[2,*]**

[1]Department of Physics, University of Washington, Seattle, Washington 98195, USA

[2]Department of Electrical and Computer Engineering, University of Washington, Seattle, Washington 98195, USA

[3]CFD Research Corporation, Huntsville, Alabama 35806, USA

*jfroech@uw.edu

**Large field-of-view (FoV) imaging in the mid-wave infrared range is essential for applications such as long-range tracking, night-vision systems, and chemical-signature detection. In many of these cases, ultra-compact and lightweight solutions are crucial, which can be facilitated by flat, sub-wavelength diffractive meta-optics. However, aberrations often preclude wide-angle imaging. In this work, we overcome these limitations by proposing a compact metalens array designed for operation at a wavelength of 3.9 µm. Each metalens is engineered to focus light from a designated incidence angle by incorporating an additional phase-compensation term, which corrects the wavefront mismatch produced under oblique illumination. Each sub-aperture captures a ~24° FoV, significantly suppressing wide-angle aberrations such as coma and field curvature. Using this aperture-array architecture, we experimentally demonstrate a 100° imaging FoV within an ultra-compact form-factor.**

## 1. Introduction

Imaging and sensing in the mid-wave infrared (MWIR, 3–5 µm) enables not only thermal object detection, but also long-range imaging due to minimal atmospheric absorption and scattering, and material identification due to characteristic molecular vibrational resonances. In several scenarios, imaging with large FoV is highly desirable. However, suffering from severe off-axis aberrations at large incidence angles, traditional lenses require multiple corrective elements, increasing size and weight. These challenges are amplified in the MWIR, where available optical materials (Ge, ZnSe, ZnS, $CaF_2$) are dense, costly, and have temperature-sensitive refractive properties that often demand thermal stabilization to maintain imaging performance [1,2]. In particular, large FoV imaging systems require fast lenses with greater curvature and complex assemblies to correct for aberrations, which results in bulky, heavy, and expensive solutions. This can severely limit portable or airborne systems that require compact MWIR optics [3–5].

Subwavelength meta-optics can overcome these size and weight limitations. Phase, amplitude, and polarization of the transmitted light, are precisely controlled by the shape and size of the nanostructure, thus implementing functionalities within a more compact system. Related works have reported functional devices based on this concept such as lenses [6–8], holographic metasurfaces [9,10], spectrometers [11,12], beam deflectors [13,14], retroreflectors [15,16], and polarization-resolving devices [17–19]. Wide-angle imaging with meta-optics has also been demonstrated using an aperture stop, quadratic phase singlet, doublets or array approaches in various applications [20–27]. Despite substantial progress, most reported works are concentrated in the visible and near-infrared spectral ranges, whereas comparatively few studies address wide-angle imaging in the MWIR. In mid-wave infrared, Shalaginov *et al.* reported 170° FoV near diffraction-limited performance at 5.2μm using a metasurface with an aperture stop, but with an aperture of only ~1 mm, restricting light collection [28]. Wirth-Singh *et al.* demonstrated a metalens triplet capable of zoom imaging with a full FoV of up to 50° at 3.4μm [29]. Yang et al presented a reconfigurable zoom metalens working at 5.2μm based on phase-change-material, achieving an FoV of 40° when switched to wide-angle mode [30].

Array-based approaches have also been pursued. Chen et al.[20] demonstrated a planar wide-angle camera with an FoV exceeding 120°, using a 1 × 17 silicon nitride metalens array mounted directly on a CMOS sensor in the visible, where the angular sector of each sub-metalens narrows from 25° near the axis to 5° at the edge of the field. Our work differs in several aspects. First, we operate in the MWIR using silicon-on-sapphire scatterers, where the unit cell period relative to the operating wavelength limits the maximum encodable angle. This limit does not arise in the same form in the visible, as quantified below. Second, we cover a comparable horizontal field with five sub-apertures along the center row, each covering a uniform 24° sector rather than one that narrows toward the edge of the field. Third, every sub-metalens is constructed from a single rotationally symmetric focusing phase, optimized once, superposed with an analytic grating phase, so that only one design is optimized and the remaining elements follow by superposition and mirror symmetry.

**Table 1. Comparison of representative wide-angle meta-optical imaging systems.**

| Ref. | Wavelength (μm) | Total FoV | Single-aperture FoV | Aperture | Near diffraction-limited | Working form | Application scenario |
| --- | --- | --- | --- | --- | --- | --- | --- |
| Shalaginov et al. [28] | 5.2 | 170° | 170° | 1 mm | Yes | Singlet + aperture stop | Fisheye imaging |
| Wirth-Singh et al. [29] | 3.4 | 50° (widest zoom) | 50° | 8 mm | No | Triplet, axially tunable | Zoom imaging |
| Yang et al. [30] | 5.2 | 40° (wide mode) | 40° | 1 mm | Yes | Reconfigurable doublet, phase-change material | Switchable zoom imaging |

| Ref. | Wavelength (µm) | Total FoV | Single-aperture FoV | Aperture | Near diffraction-limited | Working form | Application scenario |
|---|---|---|---|---|---|---|---|
| Wirth-Singh et al. [25] | 8–12 | 80° | 80° | 1 cm | No | Singlet and aperture | Thermal imaging, night vision |
| Liu et al. [26] (design only) | 3–5 | 178° | 178° | ~ 4 mm | Yes (simulated) | 3 refractive lenses + 2 metasurfaces, 29 mm track | Wide-FoV MWIR imaging |
| Chen et al. [20] | 0.47 | > 120° (horizontal) | varies from 25° to 5° | 0.3 mm per sub-aperture | Yes | 1x17 array | Planar wide-angle camera |
| This work | 3.9 | 120° design, 100° shown | ~24° | 2 mm per sub-aperture | Yes, on axis | 5×5 single-layer metalens array | Wide-FoV MWIR imaging, tracking, chemical sensing |

In this work, we explore a single layer metalens array capable of imaging over a 100° FoV at 3.9 µm, with a total device thickness of only a few hundred micrometers and improved wide-angle performance. The device consists of a 5×5 aperture array in which each metalens is based on silicon-on-sapphire scatterers and engineered to focus light from a distinct angle range covering a ~24° sub-FoV, thereby suppressing Seidel aberrations associated with large-angle illumination. The full 100° scene is reconstructed through a stitching procedure. A schematic of this imaging modality is shown in Fig. 1. Compared with conventional refractive wide-angle systems, our aperture-array approach achieves wide-angle imaging performance in a significantly more compact form factor.

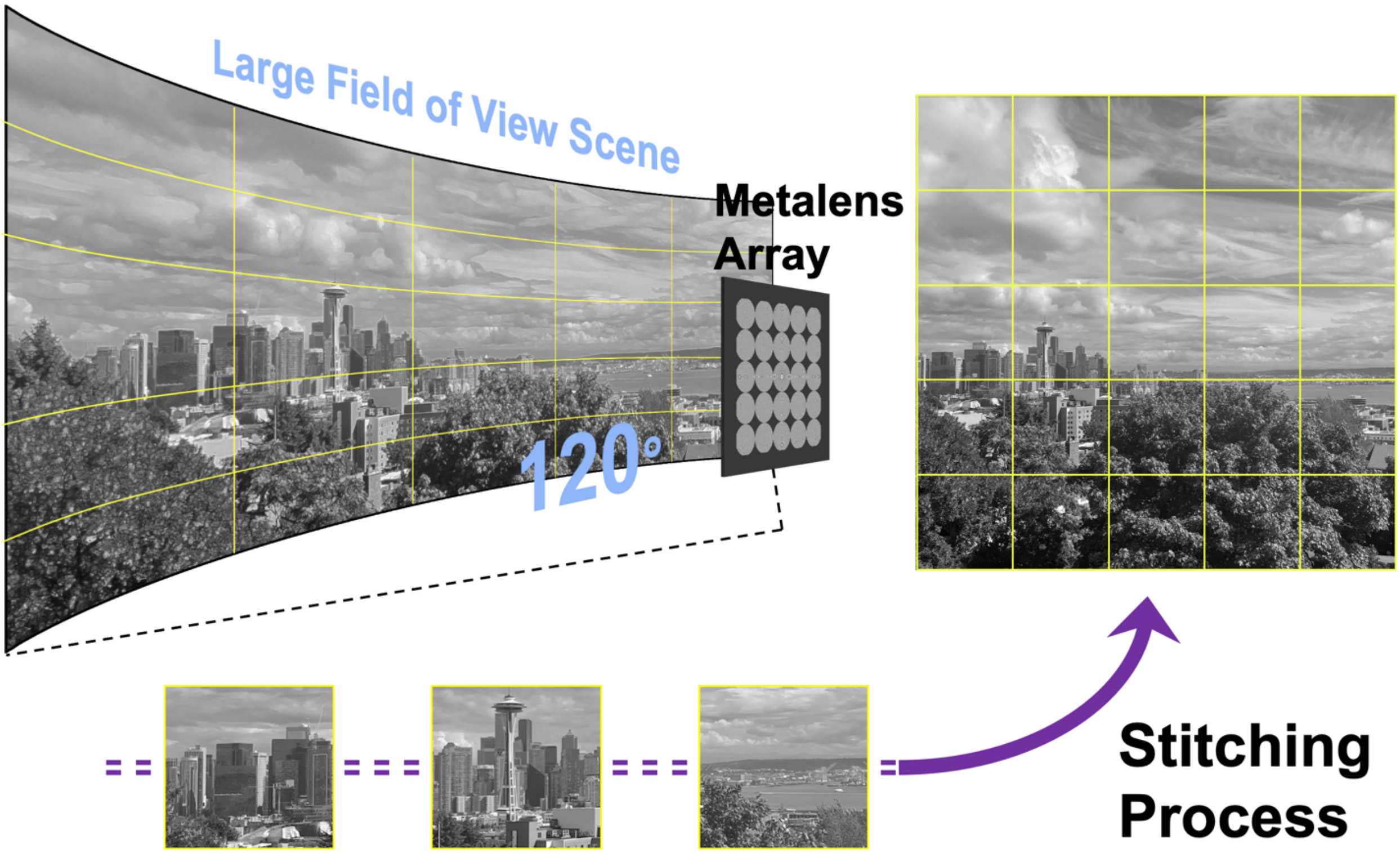

**Figure 1.** Lens array principle. Each lens is designed for a dedicated angular range (indicated by the yellow lines), collectively covering a 120° designed field of view, of which 100° is demonstrated experimentally here. A post capture stitching process then allows to reconstruct the large field of view scene.

## 2. Results and Discussion

### Design and Fabrication

The array is designed to cover a total FoV of ±60° in the horizontal direction. To achieve this, the full aperture is spatially divided into a $5 \times 5$ array of sub-metalenses. Each sub-metalens is optimized for a specific viewing section, characterized by its incident angles along the $x$ and $y$ directions with angular spacing of 24°. By assigning each sub-metalens to a distinct angular sector, the entire ±60° FoV is discretized into multiple smaller angular regions, with each sub-metalens forming an independent image.

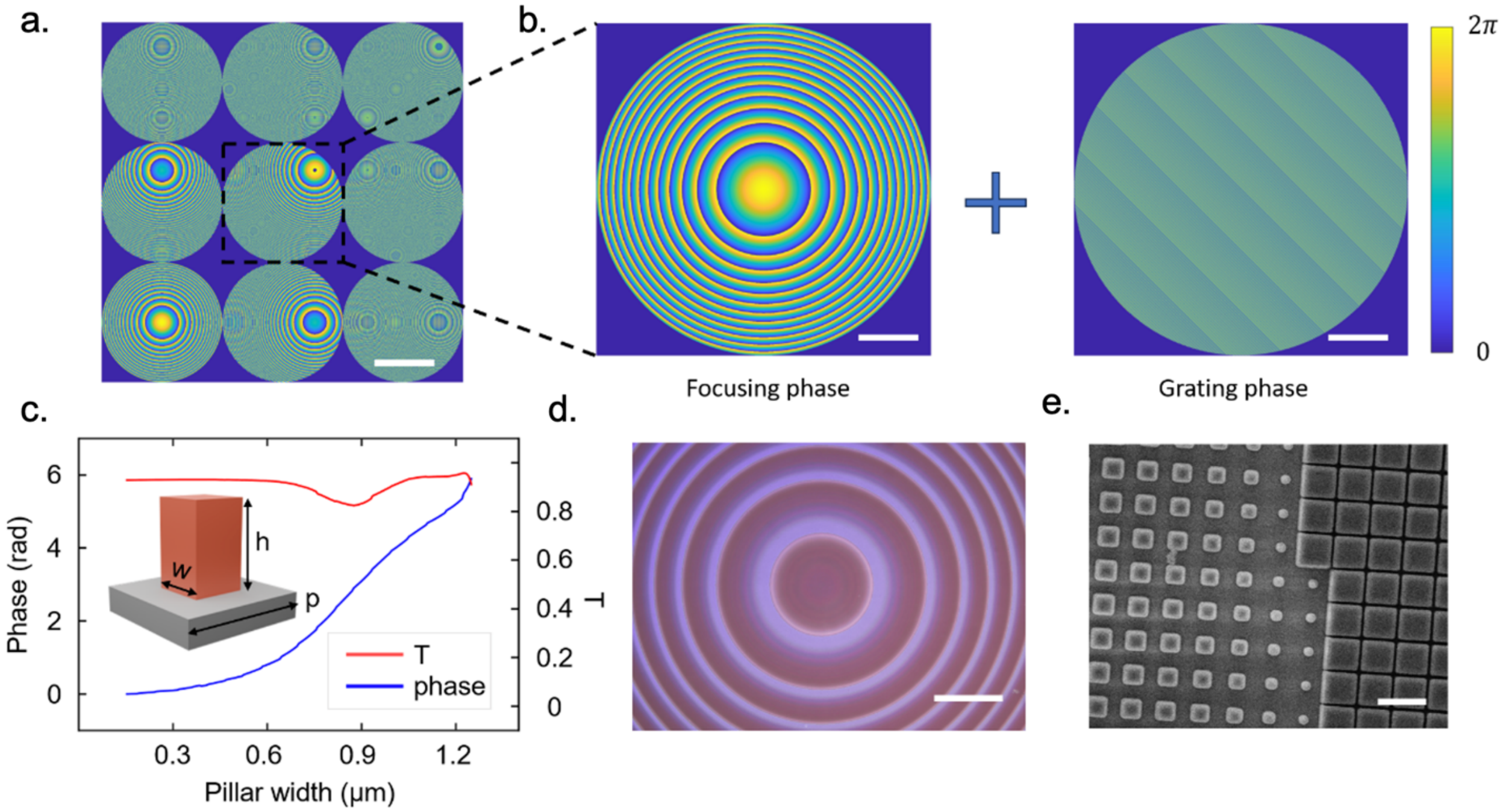

**Figure 2.** (a) Phase distributions of nine metalenses located in the upper-right quadrant, where each metalens is designed to cover a distinct angular range. The dashed box indicates a representative unit at (+24°, +24°). Scale bar: 1 mm. (b) The phase profile of each metalens is formed by superposing a common focusing phase with an individual grating phase. Scale bar: 250 μm. (c) Simulated phase and transmission as functions of nanopillar width (w) for the meta-atom library at height (h) of 1.5 μm and period (p) 1.4 μm, with an inset illustrating the silicon-on-sapphire unit-cell geometry and key structural parameters. (d,e) Optical microscope and scanning electron microscope images of the fabricated metalens array. Scale bars: 200 μm (d) and 2 μm (e).

Fig. 2(a) shows the phase distributions of nine sub-metalenses located in the upper-right quadrant of the metalens array. Each element exhibits a distinct phase profile corresponding to a different target field angle. As the viewing direction deviates from the optical axis, the phase distribution gradually transitions from a rotationally symmetric phase profile to an off-axis configuration with an additional linear phase gradient. The central metalens is designed to operate around normal incidence with a full FoV of 24°, aperture diameter of 2 mm and focal length f = 1 cm. Its rotationally symmetric phase profile is optimized using the Binary 2 surface in Zemax OpticStudio. The phase function is expressed as a polynomial expansion of the radial coordinate, given by

$$\Phi(\rho) = M \sum_{i=1}^{5} A_i \rho^{2i} \qquad (1)$$

Here, $M$ and $\rho$ denote the normalization constant and the radial coordinate, respectively, and $A_i$ are the polynomial coefficients. Incident angles were sampled at 2° intervals from 0° to 12°, and the phase profile was optimized to minimize the spot sizes across all incident angles. The optimized phase profile is shown on left in Fig. 2(b)**.** The optimized coefficients $A_i$, the normalization constant M, and the normalization radius of the Binary 2 surface are listed in Table 2.

**Table 2. Optimized Binary 2 phase coefficients of the central metalens. All coefficients are in radians and apply to Eq. (1).**

| $A_1$ | $A_2$ | $A_3$ | $A_4$ | $A_5$ | M | $R_{norm}$ |
| --- | --- | --- | --- | --- | --- | --- |
| −78.4701 | −2.6160 | +2.5941 | +0.5840 | −1.0856 | 1 | 1.000 mm |

For the remaining sub-metalenses, the phase profiles were constructed as the superposition of a focusing phase and a grating phase. The focusing phase is identical to that extracted from the Zemax optimization, while the grating phase compensates for the transverse wavevector associated with the ray corresponding to the central incident angle of each sub-metalens. The grating phase can be expressed as

$$\varphi(x,y) = -\frac{2\pi}{\lambda}(x \sin\psi + y \sin\chi) \quad (2)$$

Here, ψ and χ denote the design incidence angles along the x and y directions, λ is the design wavelength of 3.9 µm, and x and y are the in-plane coordinates measured from the center of each sub-aperture. The origin of the array is taken at the central metalens, with ψ increasing along the rows and χ along the columns in steps of 24°.

The phase profile of each individual metalens is thus obtained by superimposing the focusing phase with its corresponding grating phase. Fig. 2(b) shows a representative example. The phase profiles of the remaining sub-metalenses are generated by mirror symmetry with respect to the $x$- and $y$-axes of the central metalens, forming the full 5 × 5 metalens array.

To convert the phase profile into a feature map, we constructed a lookup table based on silicon-on-sapphire scatterers. The inset of Fig. 2(c) shows the schematic diagram of the design scatterers, where the thickness ($h$) is 1.5 µm, the pitch ($p$) is 1.4 µm, and the width ($w$) varies from 150 to 1250 nm. Finite-difference time-domain (FDTD) simulations were performed using a commercial software package (Lumerical FDTD, Ansys Inc.) to calculate the transmission and phase response of the scatterers. Fig. 2(c) shows a 2π phase coverage while maintaining high transmission.

For fabrications, ZEP 520A positive resist was spin-coated onto the chips, followed by a conductive polymer layer (DisCharge $H_2O$) to reduce charging during electron-beam exposure. Patterns were defined by 100 kV electron-beam lithography (JEOL JBX6300FS) with a dose of approximately $\sim 260\ \mu C/cm^2$ and developed in amyl acetate. An ~100 nm aluminum oxide layer was then deposited by electron-beam evaporation, followed by lift-off in N-methyl-2-pyrrolidone (NMP) overnight. Finally, the silicon layer was etched using an inductively coupled plasma reactive ion etcher (Oxford PlasmaLab System 100).

Microscope and scanning electron microscope images, as shown in Fig. 2(d) and (e)**,** point out a high and consistent fabrication quality.

To characterize the metalens performance, we first computed the Point Spread Function (PSF) using the angular spectrum propagation method and derived the modulation transfer function (MTF), as shown in Fig. 3(a). The center lens design is close to diffraction limited performance, allowing theoretically to resolve features up to ~ 50 lp/mm.

To evaluate the transmission and focusing efficiency of each unique sub-metalens, we used the discretized feature map, considering the pillar width written to the mask, and mapped these through the meta-atom library to a complex transmission. Each meta-atom was treated as a finite cell of width equal to the pitch, and the resulting field was propagated to the focal plane using angular spectrum method. We define the area-weighted transmission as the mean of $|t|^2$ over the aperture, and the focusing efficiency as the optical power within a circular integration aperture of radius $1.22\lambda f/D = 23.8$ µm centered on the focal spot, divided by the power incident on the sub-aperture. The same integration aperture is used for every element, so that the values do not depend on a per-element spot size measurement. These quantities include losses to unwanted and non-propagating diffraction orders and to light scattered outside the integration aperture.

**Table 3. Simulated transmission and focusing efficiency of the six unique sub-metalens designs.**

| Design angle | Samples per $2\pi$ of grating phase | Area-weighted transmission | Focusing efficiency | Power in non-propagating orders |
| --- | --- | --- | --- | --- |
| (0°, 0°) | — | 94% | 72% | 0.3% |
| (24°, 0°) | 6.8 | 94% | 68% | 5.4% |
| (24°, 24°) | 4.8 | 94% | 65% | 10.3% |
| (48°, 0°) | 3.8 | 94% | 60% | 16.8% |
| (48°, 24°) | 3.3 | 94% | 57% | 21.1% |
| (48°, 48°) | 2.7 | 94% | 52% | 30.6% |

As expected, the area-weighted transmission is independent of the design angle, since all elements draw on the same scatterer library. The focusing efficiency, in contrast, decreases with the steepness of the required grating phase, from 72% on axis to 52% for the corner (48°, 48°) design, with a corresponding rise in the power diverted into non-propagating orders.

To verify and assess the device performance, we experimentally measured the PSF and imaged various sections of the USAF 1951 target, as illustrated in Fig. 3(b). For all experiments, the illumination source is a fiber coupled Daylight Solutions MIRcat QCL laser tuned to 3.9 microns. The fiber end was mounted on a rotating arm to precisely control the angle relative to the metalens array, which is positioned above the rotation center. We note that an additional lens was used to relay the image from the focal plane of the metalens array to the image sensor. For all experiments, the metalens array was re-positioned to align the lens under investigation with the imaging field of the relay lens and camera. This was necessary, due to the restrictive geometry of the camera.

We note that inter-aperture crosstalk does not contribute to the results reported here, since the array is repositioned such that only one sub-aperture is aligned with the relay optics for each acquisition, and the neighboring apertures lie outside the imaging field of the relay lens. For a monolithic implementation, the geometry follows directly from Eq. (2). Light entering a sub-aperture at the design angle of a neighboring element retains an uncompensated transverse wavevector corresponding to the 24° offset, and is deflected to a transverse position of $f \cdot \tan(24°) = 4.45$ mm at the focal plane. This is slightly larger than the 4 mm sub-aperture pitch of the fabricated array, so off-design light is directed onto the image region of the adjacent sub-aperture rather than dispersed between elements. Therefore, physical baffling between the sub-aperture image regions is required for a snapshot implementation. At the current pitch, each image spans $2 \cdot f \cdot \tan(12°) = 4.25$ mm, which is slightly more than the 4 mm pitch. A baffle placed on the aperture pitch would therefore cut about 0.7° at each sector boundary. This can be avoided with a slightly larger designed overlap between sectors, or a larger aperture pitch.

The photos of the metalens array are shown in Fig. 3(c), further highlighting the thickness reduction in comparison to a refractive lens. PSF measurements for the designed angle of incidence are shown in Fig. 3(d), along with intensity line cuts through their centers. The plotted PSF intensity profiles show a narrow and symmetric peak at the center up to the array element at angle (48°, 24°), indicating that the metalens array maintains focusing performance up to this angular range. In contrast, for the most extreme design (48°, 48°), its PSF shows degrading performance, suggesting that the phase compensation model in Eq. (2) breaks down at extremely large angles. This behavior originates from the sampling of the grating phase, inducing two effects. First, Eq. (2) requires $\sin^2\psi + \sin^2\chi < 1$ for the encoded transverse wavevector to correspond to a propagating direction, while the (±48°, ±48°) corner designs give 1.05 and thus slightly exceed this bound. Second, the local period of the grating phase, $\lambda/\sqrt{(\sin^2\psi + \sin^2\chi)}$, approaches the 1.4 µm meta-atom pitch as the design angle increases. The phase ramp is then represented by progressively fewer samples per $2\pi$, and an increasing fraction of the transmitted power is diffracted into non-propagating orders, as quantified in Table 3.

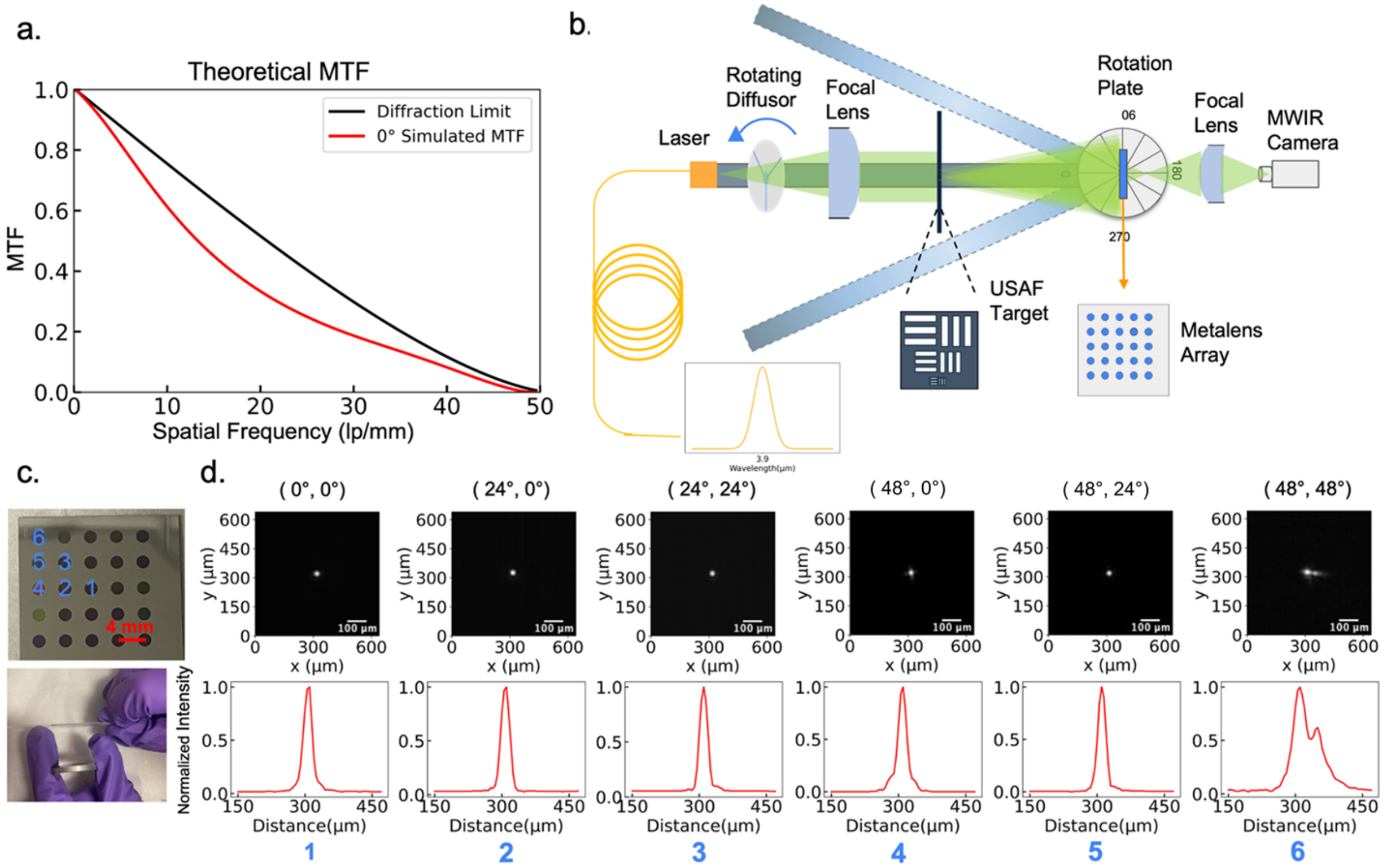

**Figure 3.** Metalens array focusing performance. (a) Simulated MTF of the central metalens, compared with the diffraction limit. (b) Experimental setup schematics for the USAF target imaging. The setup for the PSF measurement uses a similar configuration but without the rotating diffuser, focal lens, and USAF target before the metalens array. In both experiments, a rotation plate is aligned with the metalens array and used for changing the incident angle. (c) Photos of the metalens array. The top shows the front view, with the individual metalens labeled numerically. The bottom shows the comparison of the metalens array with a conventional refractive lens of the same focal length f = 1cm. (d) PSF measurements. The top shows the PSFs of each lens when incident light is at the designed angle. The bottom shows the normalized intensity of a line cut through the PSF.

To experimentally demonstrate the performance we further directly measured sections of the USAF 1951 resolution target (as illustrated also in Fig. 3(b)). For this purpose, a rotating diffuser and additional magnifying lens were used to achieve speckle free and expanded illumination conditions across the target section. Representative images at different angles of incidence and different resolutions are shown in Fig. 4(a). We extracted the contrast from the captured images after background subtraction and correlated specific line pairs to angular frequency. Fig. 4(b) summarizes the extracted contrast modulation for five of the six fundamental lenses, along with a comparison between the measured contrast modulation and theoretical MTF. Notably, for incidence angles up to (24°, 24°), the contrast modulation values fall close to the theoretical curve, indicating strong contrast preservation over a wide angular range. Some values are slightly higher than the theoretical curve. These deviations are small and within the measurement uncertainty discussed below. Importantly, the overall contrast modulation remains high across the measured spatial-frequency range, confirming robust imaging performance of the metalens array. Even at larger angles of (48°, 0°) and (48°, 24°), the array maintains measurable contrast modulation of approximately 0.3 at 0.1 cycles/mrad, suggesting a gradual performance degradation rather than abrupt failure at larger incidence angles.

The extraction procedure to calculate the contrast was conducted as following, first a dark frame acquired with the source shuttered was subtracted from every captured image prior to the contrast extraction. Contrast was then extracted for USAF 1951 line-pair groups of known spatial frequency at the target, placed at an object distance of 50 ± 3 mm, and converted to angular frequency in object space as the product of the spatial frequency at the target and this distance. At 50 mm, 1 lp/mm corresponds to 0.05 cycles/mrad, so the 3.56 lp/mm and 5.66 lp/mm groups in Fig. 4(a) correspond to 0.178 and 0.283 cycles/mrad. The horizontal error bars reflect the ±3 mm (±6%) uncertainty in the object distance, and the vertical error bars the standard deviation of the contrast values averaged along the length of each bar. Through the slope of the MTF, the distance uncertainty also adds to the uncertainty of the expected contrast. Together with the contrast standard deviation, this covers the points that lie above the simulated curve. We did not attribute these small deviations to a single mechanism, and they do not change any conclusion drawn from the measurement. We note that the curve plotted in Fig. 4(b) is the on-axis simulated MTF and serves as a reference rather than a per-angle prediction.

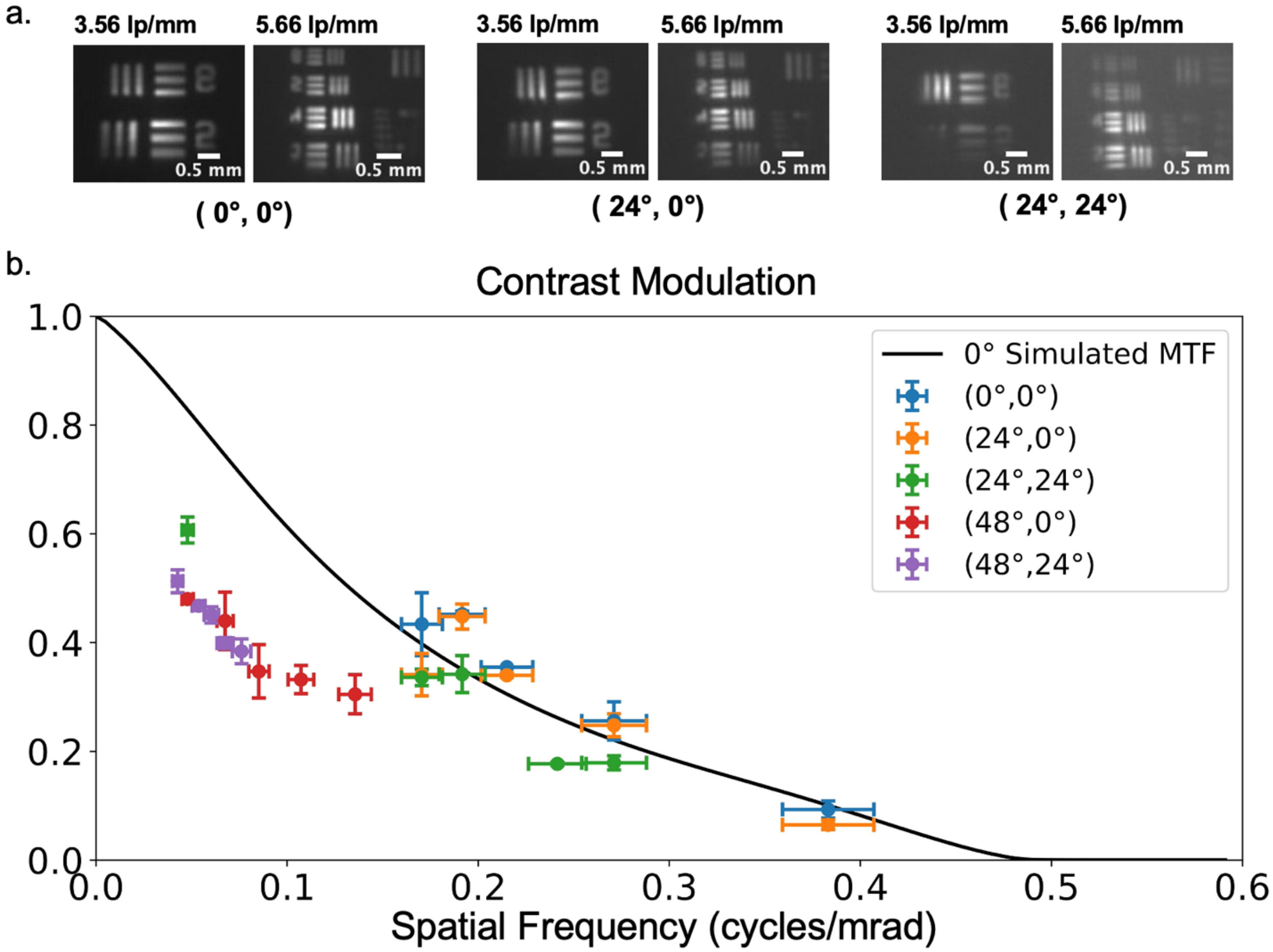

**Figure 4.** USAF Target Imaging with the metalens array. (a) Images of different parts on the USAF targets from different metalenses on the array. (b) Contrast modulation extracted from the USAF imaging for metalenses designed at different angles of incidence. The black line is the simulated MTF of the central metalens from Fig. 3(a), shown as a reference. Horizontal error bars show the uncertainty in object distance, vertical error bars the standard deviation of the contrast along each bar. The simulated MTF of each metalens is shown in Fig. 7.

To demonstrate wide-angle imaging, we performed a 100° FoV experiment using the center row of the aperture array. The experimental setup is shown in Fig. 5(a) and (b), with a custom target, showing “UNIVERSITY OF WASHINGTON AT SEATTLE NOISE LAB”. This target was curved around the array to span 100° at the target imaging distance. Due to limited illumination area, the rotational arm was stepped in 2° increments to capture images across the full angular range. In this configuration, the center and inner-side lenses each cover a 24° sub-FoV, while the two outer-side lenses capture 14° each. The camera FoV is set to match a 24° angular span, allowing one lens to be imaged per frame. Images captured at each rotation step are summed to reconstruct the full sub-FoV for each lens. The reconstructed sub-fields from all lenses are then stitched together to produce the complete 100° scene as shown in Fig. 5(c). The final stitched result shows each center-row lens can produce clear images continuously across its designed 24° FoV range.

The reconstruction does not rely on a feature-based registration algorithm. Each sub-metalens is assigned a fixed angular sector by design, and the sub-images are placed according to these known design angles. No additional distortion correction, or feature matching was applied. The sub-fields are designed to tile without overlap at a nominal 24° spacing, so some boundaries and seams are visible , which correspond to the design sector boundaries rather than to a registration error. Each frame was individually normalized before the frames acquired at successive rotation steps were combined, which removes frame-to-frame intensity variation arising from the non-uniform QCL illumination. This normalization is applied per frame and is not calibrated. Thus Fig. 5(c) rather demonstrates the spatial resolution and field coverage. Since the reconstruction consists of summing the frames acquired at each rotation step and placing the resulting sub-fields at fixed positions, its computational cost is negligible compared to the frame acquisition.

We emphasize that the sequential capture used here, i.e. repositioning the array so that each sub-metalens is aligned with the relay optics and camera, and stepping the illumination arm in 2° increments, is imposed by the limited illumination area of the QCL source and by the restrictive geometry of the MWIR camera, which requires a cooling window in front of the sensor and not by the device architecture. In a monolithic implementation, each sub-aperture would image onto its own region of a single focal plane array and all sub-fields would be captured simultaneously. The same purely geometric placement would still apply, since the angular assignment of each sub-metalens is fixed at the design stage.

## Design trade-offs and comparison with single-aperture approaches

Essentially, the array trades resolution for aberration control. Dividing a fixed aperture width $D$ into $N$ sub-apertures per dimension gives each sub-metalens a diameter $D/N$, so its diffraction-limited angular resolution degrades as $N$, while the angular sector it covers narrows by the same factor. Resolvable points per sub-field therefore scale as $1/N^2$, and collected power likewise, since each sub-aperture accepts only its own sector. However, aberration improves significantly because every sub-metalens works over a narrow angular range about its design angle, where aberrations stay small and a single rotationally symmetric focusing phase suffices.

There are two limits that the angular offset can compensate, and together they set $N = 5$ at 24° spacing. First, Eq. (2) requires $\sin^2\psi + \sin^2\chi < 1$ for the encoded wavevector to propagate; the $(\pm 48°, \pm 48°)$ corners give 1.05 and slightly exceeds it. Second, the grating period $\lambda/\sqrt{(\sin^2\psi + \sin^2\chi)}$ approaches the 1.4 µm meta-atom pitch as the angle grows, so the ramp is sampled less frequently per Fresnel zone and more power is diffracted into non-propagating orders, 30.6% at the corner against 0.3% on axis, as quantified in our response to Comment 3.1. A finer pitch could relax this limit, at the cost of a higher etch aspect ratio.

Finally, we note that single-aperture wide-FoV meta-optics work by placing a stop at a distance ~f from the surface, so that the chief-ray footprint walks across the surface with field angle. This requires a much larger area than the aperture and a standoff of order the focal length, giving back in free space much of what was saved by removing the refractive stack. The array instead assigns each angular sector to its own sub-aperture, so the multiplexing is done by the layout of the surface. No standoff is needed and the optic stays a single layer a few hundred micrometers thick.

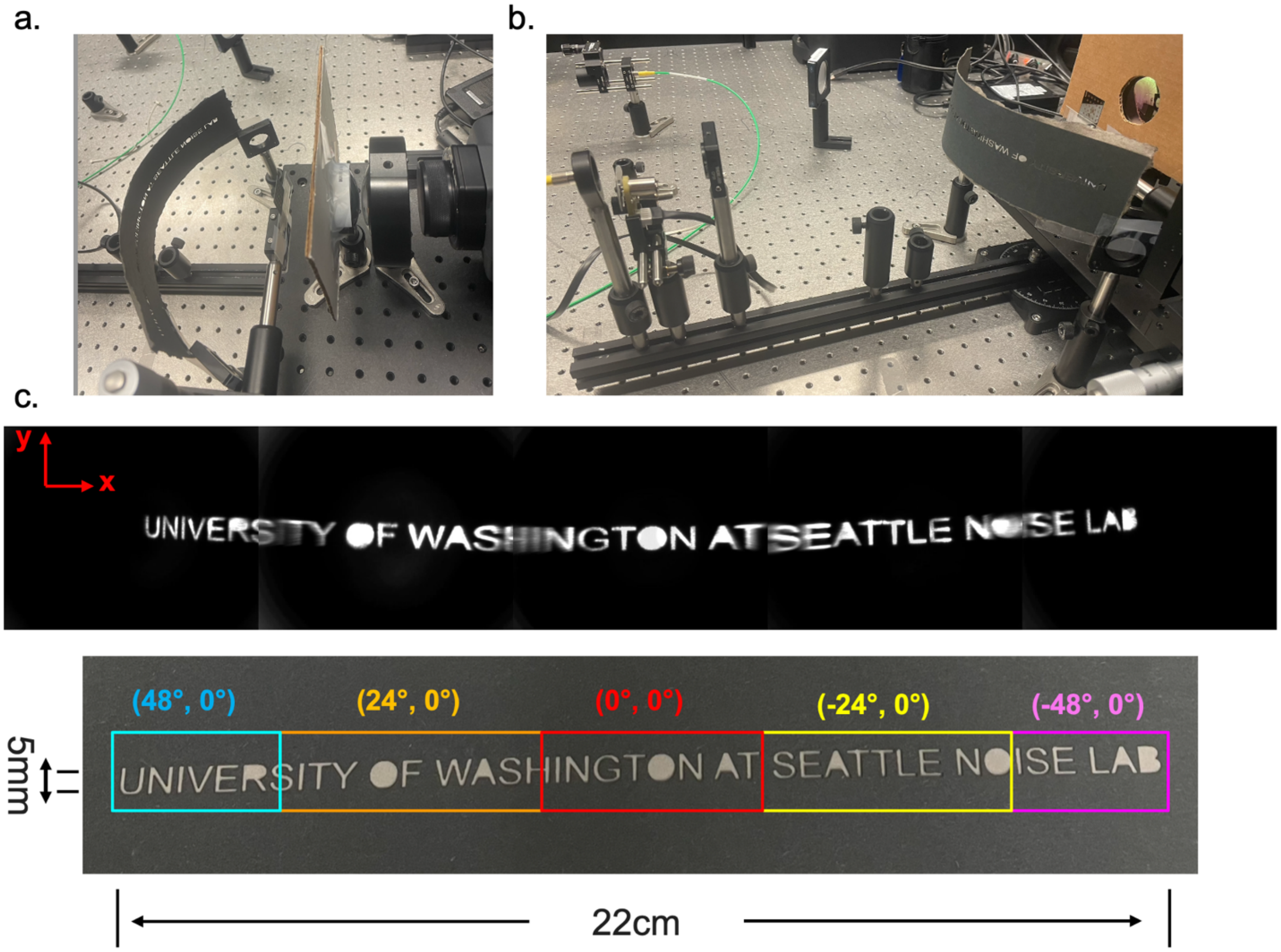

**Figure 5.** Experimental wide-angle imaging results using the center row lenses of the metalens array. (a) and (b) Photos of the experimental setup. The target is curved with a viewing angle of 100° around the metalens array. (c) Final results recover the full 100° field of view after a simple stitching process. The ($\boldsymbol{\varphi_x}$ **,** $\boldsymbol{\varphi_y}$) labeled at the top represents the designed angle of the lens.

## 3. Conclusion

In conclusion, we have demonstrated a compact and ultrathin metalens aperture array capable of wide-angle MWIR imaging. Through PSF characterization, USAF target measurements, and a stitched 100° real-scene reconstruction, we validate the functionality and robustness of the design, achieving a 100° FoV within constraints of the current experimental platform. This work highlights aperture-array meta-optics as a promising route toward lightweight, wide-field MWIR imaging systems that overcome the bulk, complexity, and material constraints of conventional optics.

**Acknowledgement**

Funding for this work was supported by the federal SBIR program. Part of this work was conducted at a National Nanotechnology Coordinated Infrastructure (NNCI) site at the University of Washington with partial support from the National Science Foundation.

Approved for public release: distribution is unlimited. (AFRL 2026-1911)

### Disclosure

A.M. is a cofounder of Tunoptix, which aims to commercialize meta-optics technology. CFD Research is working to commercialize metasurface technologies (Z.C.). The other authors declare no competing interests.

## Appendix A: Simulated point spread functions and modulation transfer functions

The efficiency analysis described in Section 2 also yields the simulated PSF of each unique sub-metalens design, evaluated at its own design angle. These results are shown in Figs. 6 and 7. As above, each element was evaluated from its discretized feature map, with the meta-atoms treated as finite cells of width equal to the 1.4 µm pitch, and the field was propagated to the focal plane using the angular spectrum method with non-propagating components discarded.

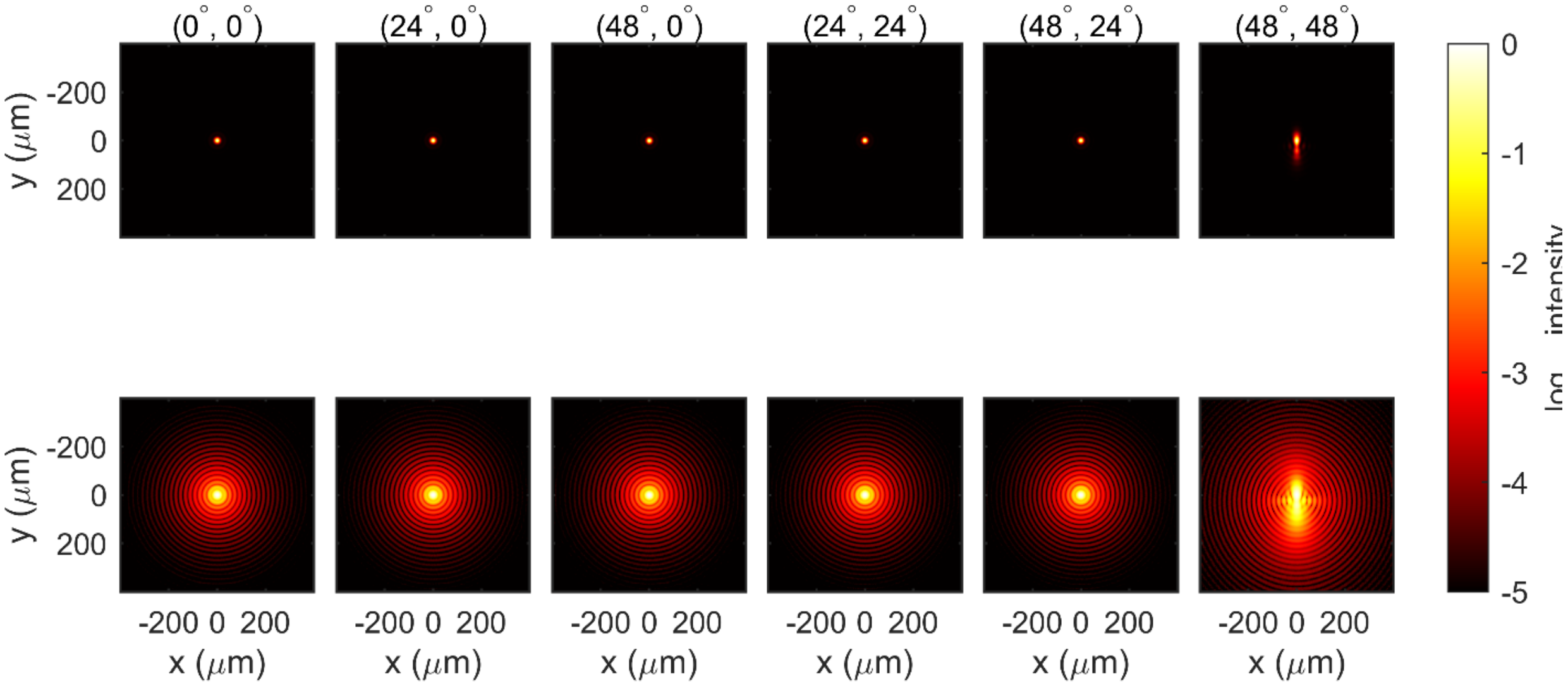

**Figure 6.** Simulated PSFs of the six unique sub-metalens designs, evaluated at their respective design angles. The top row shows a linear intensity scale, the bottom row a logarithmic scale clipped at five decades, which highlights the redistribution of power into the surrounding rings as the grating phase becomes more coarsely sampled.

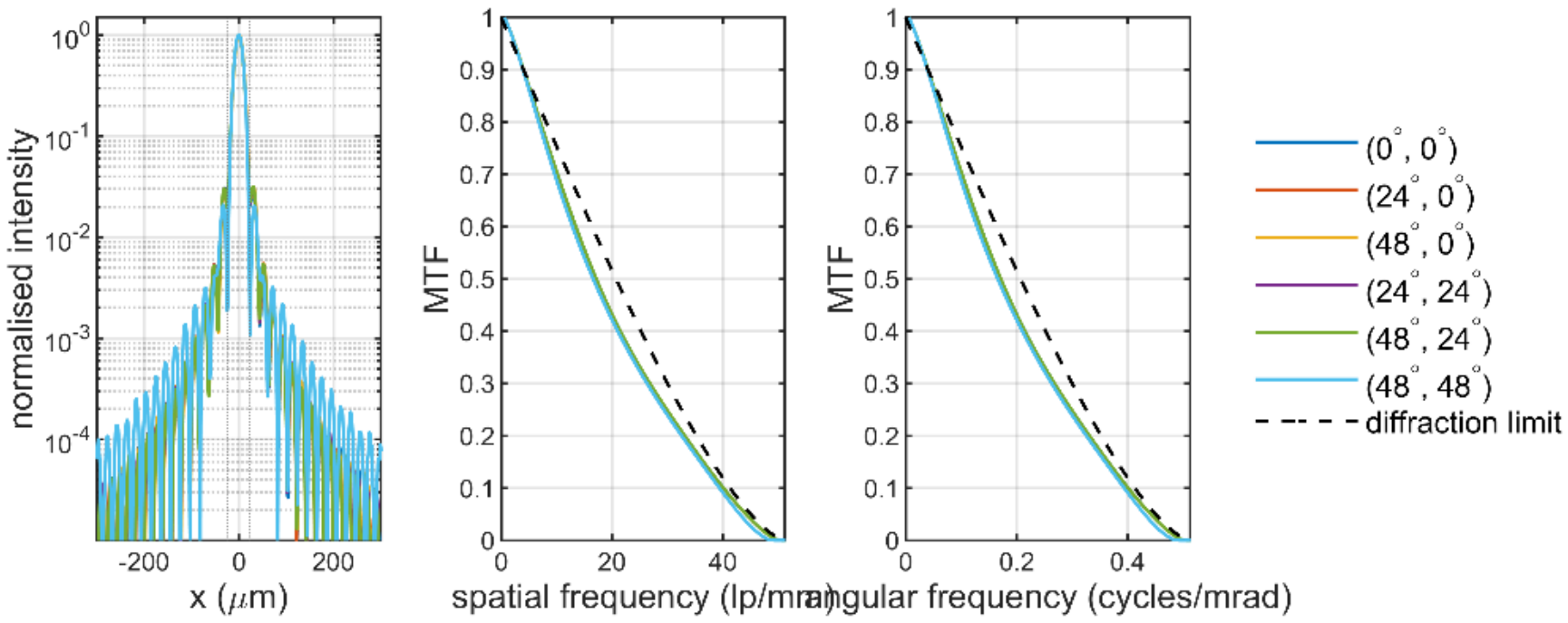

**Figure 7.** (a) Cross sections through the simulated PSFs on a logarithmic intensity scale. The dashed lines indicate the integration aperture used for the focusing efficiency. (b) Simulated MTF of each sub-metalens against the spatial frequency at the focal plane, with the diffraction-limited response of a circular aperture of the same diameter shown for reference. (c) The same curves plotted against the angular frequency in object space, for direct comparison with Fig. 4(b).

All six elements are close to the diffraction limit at their design angle, and their MTFs differ only slightly. The power lost to diffraction orders that do not propagate lowers the focusing efficiency in Table 3, but it barely changes the shape of the focal spot. We note that the curve plotted in Fig. 4(b) is the on-axis simulated response and is included there as a reference, whereas the per-element predictions in Fig. 7 provide the corresponding comparison for each measured sub-metalens.